\documentclass[runningheads]{llncs}
\usepackage[T1]{fontenc}
\usepackage{graphicx}
\usepackage{url}
\usepackage{placeins}
\usepackage[raggedrightboxes]{ragged2e}

\usepackage{listings}
\begin{document}
\title{Trail Detection in night sky images on HPC}
\titlerunning{Trail Detection in night sky images on HPC}

%
\author{Olivier Parisot\inst{1}\orcidID{0000-0002-3293-3628}, Diogo Ramalho Fernandes\inst{1}\orcidID{0009-0008-3187-3468} }
\authorrunning{O. Parisot, D. R. Fernandes}

\institute{
	Luxembourg Institute of Science and Technology (LIST) \\ 
	5 Avenue des Hauts-Fourneaux, 4362 Esch-sur-Alzette, Luxembourg \\ 
	\email{olivier.parisot@list.lu}
}

\maketitle              
\begin{abstract}
Smartphone photography has advanced considerably over the years, particularly in low-light conditions. With improved sensors, advanced noise reduction and night modes, smartphones can now capture detailed widefield astronomical images, from the Moon to deep sky objects. These innovations have transformed them into pocket telescopes, making astrophotography more accessible than ever. In this paper, we describe AstroSmartphoneDataset, a collection of widefield astronomical images acquired since 2021 using recent smartphones. We demonstrate how this dataset enables the training of Deep Learning models for detecting satellite trails. Specifically, we describe the training and evaluation of models based on different architectures (YOLO, RET-DETR), and we highlight the use of High-Performance Computing (HPC) to parallelize computations, particularly for conducting robustness assessments.

\end{abstract}

\section{Introduction}
\label{sec:intro}

In recent years, astrophotography has become increasingly accessible, whereas it was once limited to experienced enthusiasts with specialized equipment \cite{Woodhouse2015}.
Thus, there are many ways to take pictures of celestial objects such as the Sun, the Moon, the planets of the Solar System and Deep Sky Objects (DSO) -- for both amateur and professional astronomers.

Installations combining small optical instruments (such as 60mm diameter refractors) with inexpensive CMOS cameras enable astrophotography and Electronically Assisted Astronomy (EAA, sometimes called \textit{Video Astronomy}) to image most DSO with good details \cite{Ashley2017}, but the process requires specific equipment and advanced technical skill to set it up and use it properly.
To obtain high-quality results, large-diameter instruments coupled with ultra-sensitive CMOS cameras enable displaying stunning images of Jupiter, exploring outer Solar System \cite{arimatsu2025oases}, discovering unknown DSO \cite{drechsler2023discovery}, or even detecting transient objects \cite{romanov2022contribution}.
Here again, more expensive and complex equipment is required, as well as considerable know-how.


In last years, smartphones have made spectacular gains in terms of photography, whether in terms of sensors or on-board software processing, equalling or even surpassing the capabilities of digital cameras.
It is therefore possible to use smartphones as imagers, whether or not in combination with complementary devices.
One example is Hestia, an instrument that amplifies the capabilities of a smartphone to photograph the Moon, the Sun and even the brightest DSOs \footnote{\url{https://vaonis.com/fr/pages/product/hestia}}. 

In this work, we present AstroSmartphoneDataset, a dataset of images captured between 2021 and 2025 with four different smartphones, using the device's built-in sensor and processing, without any additional optical instruments.
Such dataset has both academic and practical applications. 
Scientifically, it enables to design automated systems for satellite detection and space debris monitoring (crucial for Space Situational Awareness), by serving as valuable training data for Deep Learning models in automated object recognition and classification.
Moreover, it can be used as an educational resource for teaching astronomy and image processing techniques.

The present paper is structured as follows. 
In Section \ref{sec:related}, we briefly list recent work related to the use of these devices in astronomy.
We present in detail the dataset collected and prepared in Section \ref{sec:data}. 
Finally, we discuss a potential application with streaks detection in Section \ref{sec:usecase}, we list additionanal potential use-cases in Section \ref{sec:discussion}, and we propose some perspectives in Section \ref{sec:conclusion}.

\section{Related works}
\label{sec:related}

Smartphones capable of producing high-quality astronomical images are fairly recent \footnote{\url{https://en.wikipedia.org/wiki/Camera_phone}}, but we can find references such as \cite{kim2014fabrication} or \cite{sohib2018low} in which the authors combine them and optical devices to enable the practice of EAA.
Smartphone manufacturers have put so much effort into their low-light photography features that these objects have begun to be of real interest for capturing night sky images when plugged with other instruments \cite{falkner2020astrophotography}.

Last years, the use of these devices has begun to spread for educational purposes on the subject of capturing widefield views of constellations from the Southern Hemisphere \cite{paula2021low}, for outreach activities to teach astronomy concepts through Moon phases observation \cite{malchenko2024smartphones}.
In \cite{fisher2022smartphone}, the authors show how modern premium smartphones can be compared to Digital Single-Lens Reflex (DSLR) to take astronomical pictures (for instance of Milky Way).
Even NASA has published a detailed guideline to learn how to use smartphone to observe any kind of celestial targets \footnote{\url{https://science.nasa.gov/learn/heat/resource/a-guide-to-smartphone-astrophotography/}}.
Nowadays, these devices not only have sensors but also the on-board computing capacity to produce, alone or with telescopes support, formidable results in lunar, solar and deep-sky observation \cite{lecureuil2024photographier}.

To the best of our knowledge, there is currently no amateur-accessible database of astronomical images taken with smartphones, such as a sky survey.
In the next section, we describe a dataset of such images that we have been collecting and preparing since 2021.

\section{Dataset description}
\label{sec:data}

Introduced in \cite{data2025}, AstroSmartphoneDataset is a collection of widefield astronomical images captured with Android smartphones by using Pixel Camera (also called Google Camera or GCam), a Google mobile application allowing to take long-exposure astronomical images with a large field of view \footnote{\url{https://en.wikipedia.org/wiki/Pixel_Camera}}. 
The \textit{astrophotography mode} of this mobile application allows to capture and produce long-exposure frames to reduce noise, enhance details, improve dynamic range, while preserving non-astronomical elements like buildings and landscapes, ensuring a natural look.

In order to test Deep Learning algorithms as part of research projects carried out at the Luxembourg Institute of Science and Technology (LIST), images have been collected between 2021 and 2025 from different locations in France.

These widefield images allow you to admire the Milky Way (our galaxy) at different times of the year, as well as other parts of the sky, including well-known constellations such as Orion or the famous Big Dipper.

To do this, we have used four smartphones, each with different sensors and calculation capabilities:
\begin{itemize}
\item Pixel 4a: 12.2 MP rear camera, f/1.7 aperture, HDR+ technology.
\item Pixel 6: dual rear cameras, 50 MP wide-angle and 12 MP ultra-wide.
\item Pixel 8a: dual rear cameras, 64 MP wide-angle and 13 MP ultra-wide.
\item Pixel 8Pro: triple rear cameras, 50 MP wide-angle, 48 MP ultra-wide, and 48 MP telephoto.
\end{itemize}

Data was acquired over a long period of almost four years, in different regions of France (mainly in the north-east in a non-urban area, in the north in the countryside, in the south by the sea, in the centre in the mountains): these different locations have a Bortle level between 4 and 8 (it is a 1-to-9 rating system indicating light pollution levels: the lower the number, the darker the sky and the better the conditions for stargazing \cite{bortle2001bortle}).

\begin{figure}[h]
	\centering
	\includegraphics[width=.6\linewidth]{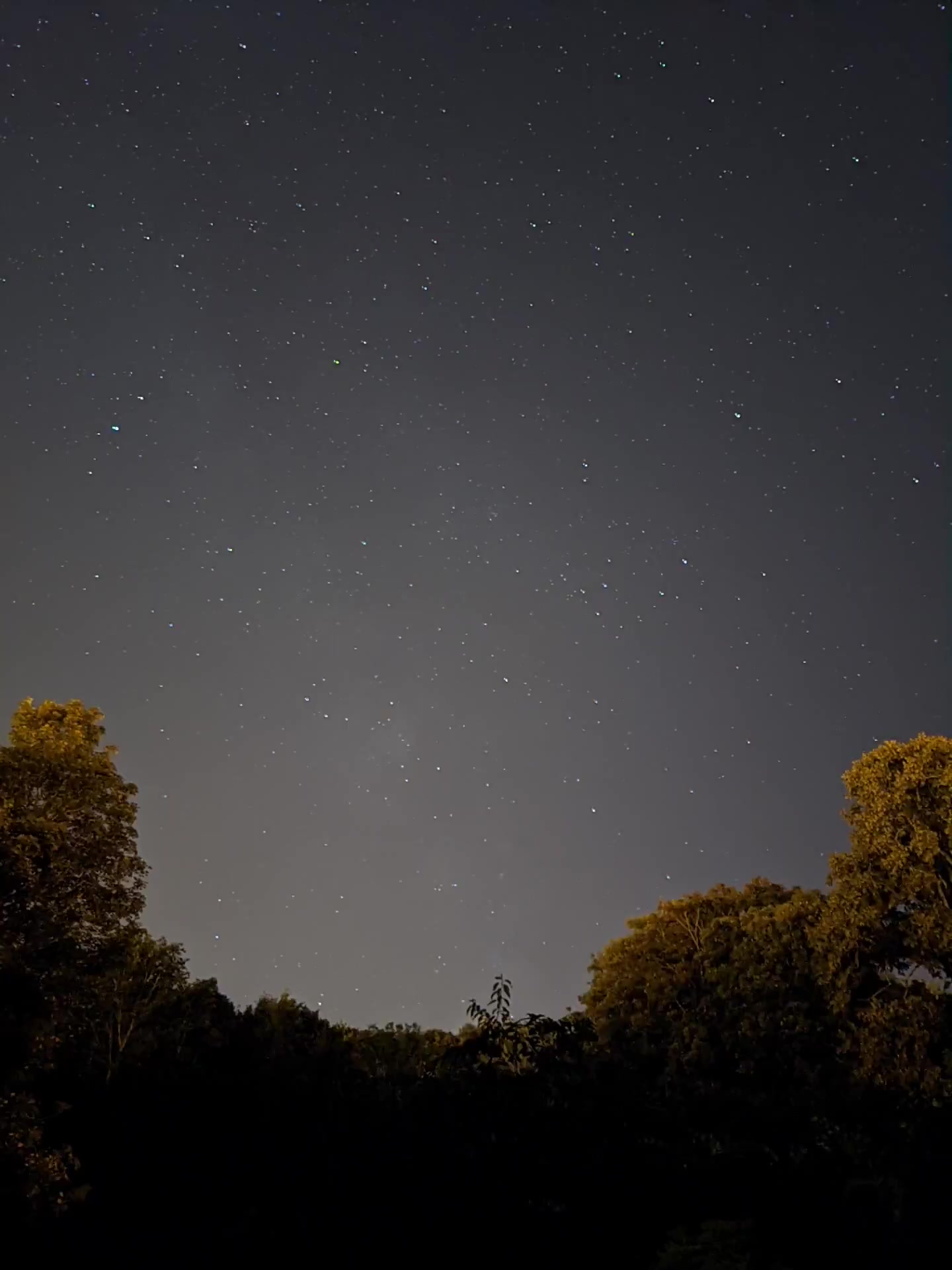}
	\caption{First image of AstroSmartphoneDataset, captured with a Pixel4a (30/7/2021) \cite{data2025}.} 
	\label{fig:dataset}
\end{figure}

As these smartphones were not released at the same time and we didn't have them at our disposal when we started collecting data, we used them in chronological order: first the Pixel4a, then the Pixel8Pro, then the Pixel6 and the Pixel8a.
The first image was captured on 30/7/2021 with a Pixel4a (\figurename~\ref{fig:dataset}) while the last image was taken from 18/3/2025 with a Pixel8a.

Data acquisition required the use of often ingenious techniques to orientate and stabilise the phones during capture. 
Indeed, the idea was to never have exactly the same point of view, so the smartphone used was sometimes placed on a chair, on a table, on the floor, held against another object such as a bottle, etc. 
The main constraint was to ensure that the phone was stable during image capture (requiring the use of the timer, to avoid shaking after pressing the buttons). 

Images were taken under different weather conditions (clear sky, foggy sky, almost overcast sky), in order to obtain an heterogeneous set.
In practice, the photo mode used means that the stars can be captured on the uncovered parts of the night sky, even if the other part is cloudy.

There was no strict curation of collected images: only really bad images were ignored after capture and then not included in the dataset (for example, blurry images due to incorrect use of the smartphones).

As a result, AstroSmartphoneDataset contains 4635 medium-resolution and 197 high-resolution RGB images in JPEG format (minimal compression), and each RGB image has a minimal resolution of 1440 $\times$ 1920 pixels: they were obtained after registration, stacking and post processing of one-second shots, giving final images corresponding to a cumulative exposure time of 4 minutes.

The GCam application produces two kinds of data: high-resolutions images and timelapses (under the form of short MP4 movies) of 1 second. 
These timelapses are also the result of post-processing (i.e., alignment, stacking and HDR), and we use them to extract additional images, albeit at a lower resolution than the previous images.

The unique characteristic of the images in the dataset is attributable to two factors. 
Firstly, the widefield of view through which the images were captured, and secondly, the special processing carried out by the GCam application. 
The resulting images thus combine elements of astronomical images, characterised by a field of stars, and potentially very bright galaxies and nebulae, with elements from the landscape at the time the shot was taken, such as houses, walls, roofs and trees.

AstroSmartphoneDataset is available in an open archive on Zenodo \cite{parisot_2025_14933725}.

\section{Trails detection}
\label{sec:usecase}

A notable feature of the AstroSmartphoneDataset is the significant presence of streaks in the high-resolution images, and particularly in the medium-resolution images derived from the timelapses movies.
The aforementioned streaks are typically observed in the form of lines exhibiting varying degrees of thickness and continuity, and are attributed to various sources such as satellites, airplanes, and even meteors \cite{nir2018optimal}: these lines are often problematic in astrophotography because they lead to data loss and generate additional work to remove them (unpainting).

Traditionally, the detection of such moving objects is a key challenge in Computer Vision, and common techniques include: Background Subtraction (identifies changes between frames by modeling the background), Optical Flow (Estimates pixel motion across frames \cite{farneback2003two}), Deep Learning (Convolutional Neural Networks or Recurrent Neural Networks for feature extraction and tracking).
In \cite{petit2004highly}, the authors discuss a method for detecting moving objects in astronomical images using photometric variation analysis and image subtraction techniques: it focuses on improving the detection of faint sources by optimizing background modeling and noise reduction. 
\cite{lee2023journey} presents a Deep Learning approach for detecting moving trans-Neptunian objects (TNOs) in large sky surveys: it uses Convolutional Neural Networks trained on artificially generated sources in time-series images from the CFHT MegaCam.
The method presented in \cite{huang2024space} is applied to tracking dynamic space targets, such as satellites and space debris, using image sequences for motion detection and DeepSORT for tracking.

A potential application of the AstroSmartphoneDataset is the construction of an annotated dataset, which can be utilised to train an automatic detection model based on YOLO (You Only Look Once) \cite{jegham2025yoloevolutioncomprehensivebenchmark}.
YOLO is a real-time object detection method that analyze an entire image in a single pass, identifying and localizing multiple objects simultaneously with high speed and accuracy. 

\begin{figure}[h]
	\centering
	\includegraphics[width=.99\linewidth]{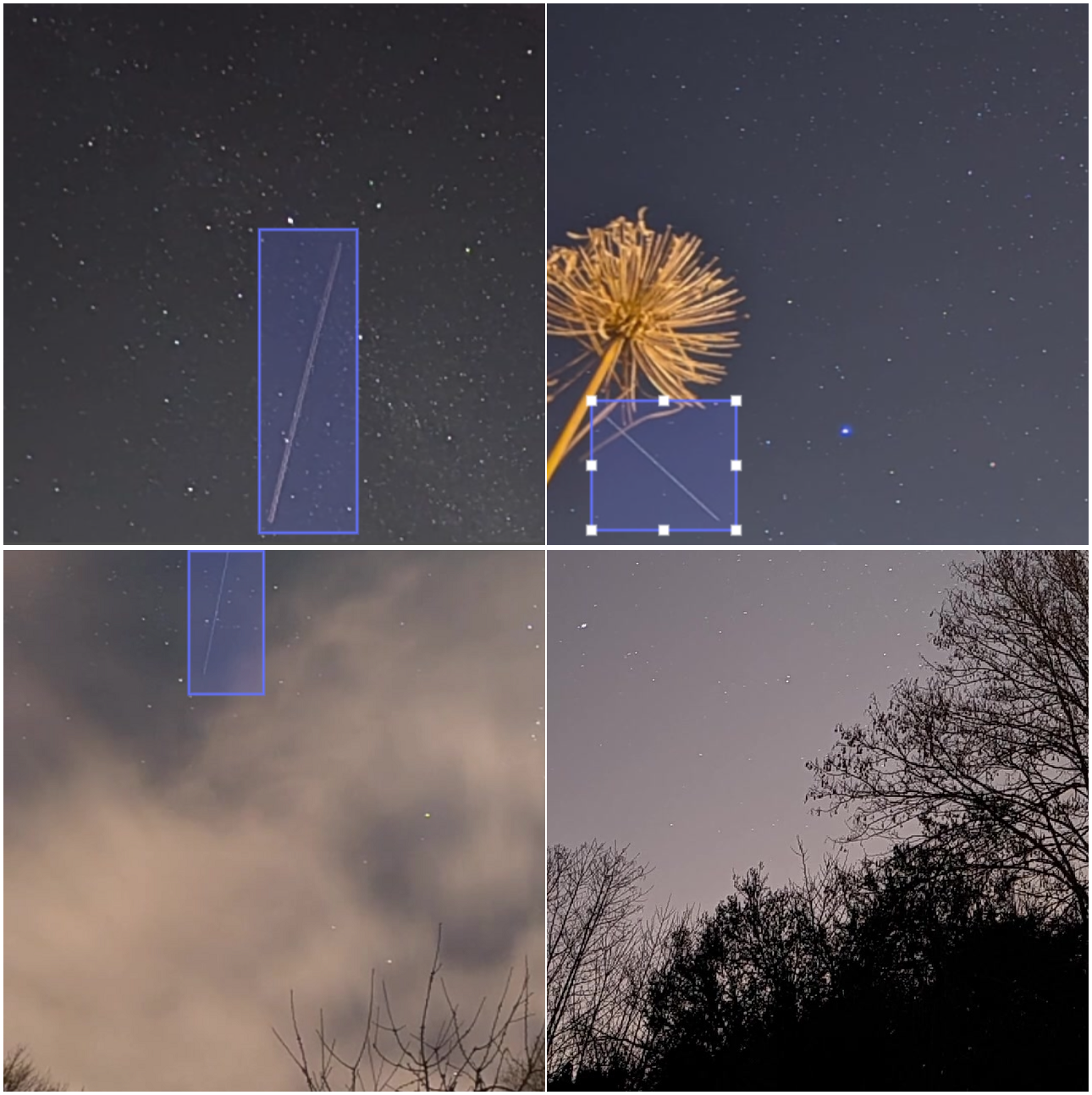}
	\caption{Four 640 $\times$ 640 patches of annotated image: the last image is for background, i.e. without label \cite{data2025}.} 
	\label{fig:annotations}
\end{figure}

As a first step, we have manually selected images and split them into 640 $\times$ 640 patches and we have annotated the streaks with the MakeSense tool \footnote{\url{https://www.makesense.ai}}, and we have stored images and labels by using the YOLO format: 403 images for training, 88 images for validation, 163 images for test (\figurename~\ref{fig:annotations}).
Given that our images contain night sky, landscape features and streaks to be detected, we have kept background images (i.e. without labels) in each of these sets, to show that features that might look like streaks (house edges, tree branches, etc.) are not.

Following a work described in \cite{data2025}, we have trained different versions of YOLO released between 2022 and 2024 (v5, v8, v11, v12), with different sizes (tiny, normal, extra-large), by using the Ultralytics Python package \footnote{\url{https://pypi.org/project/ultralytics/}} without specific customization.
YOLO-v8, from Ultralytics, follows similar defaults but with slight adjustments and improved augmentation handling. 
YOLO-v11 extends YOLO-v8 and includes automatic tuning over hyperparameter ranges to optimize training dynamically.

We have also trained RT-DETR models (Real-Time Detection Transformer) -- an object detection model based on transformers, designed to achieve fast and accurate real-time detection by combining the efficiency of one-stage methods with the power of transformer architectures \cite{zhao2024detrs}.

Training was set up to 400 epochs, with early stopping (patience, max 100) based on validation loss to avoid overfitting.

Models accuracies were evaluated by using the standard object detection metrics:
\begin{itemize}
    \item \textbf{Precision} = $\frac{TP}{TP + FP}$: proportion of predicted DSO that are correct.
    \item \textbf{Recall} = $\frac{TP}{TP + FN}$: how many actual DSOs were correctly detected.
    \item \textbf{mAP@50} (mean Average Precision at IoU threshold 0.50): detection performance with a relaxed overlap requirement.
    \item \textbf{mAP@50–95}: mAP over multiple IoU thresholds (from 0.50 to 0.95, step of 0.05), reflecting both localization and classification accuracy.
\end{itemize}

\begin{figure}[h]
	\centering
	\includegraphics[width=.99\linewidth]{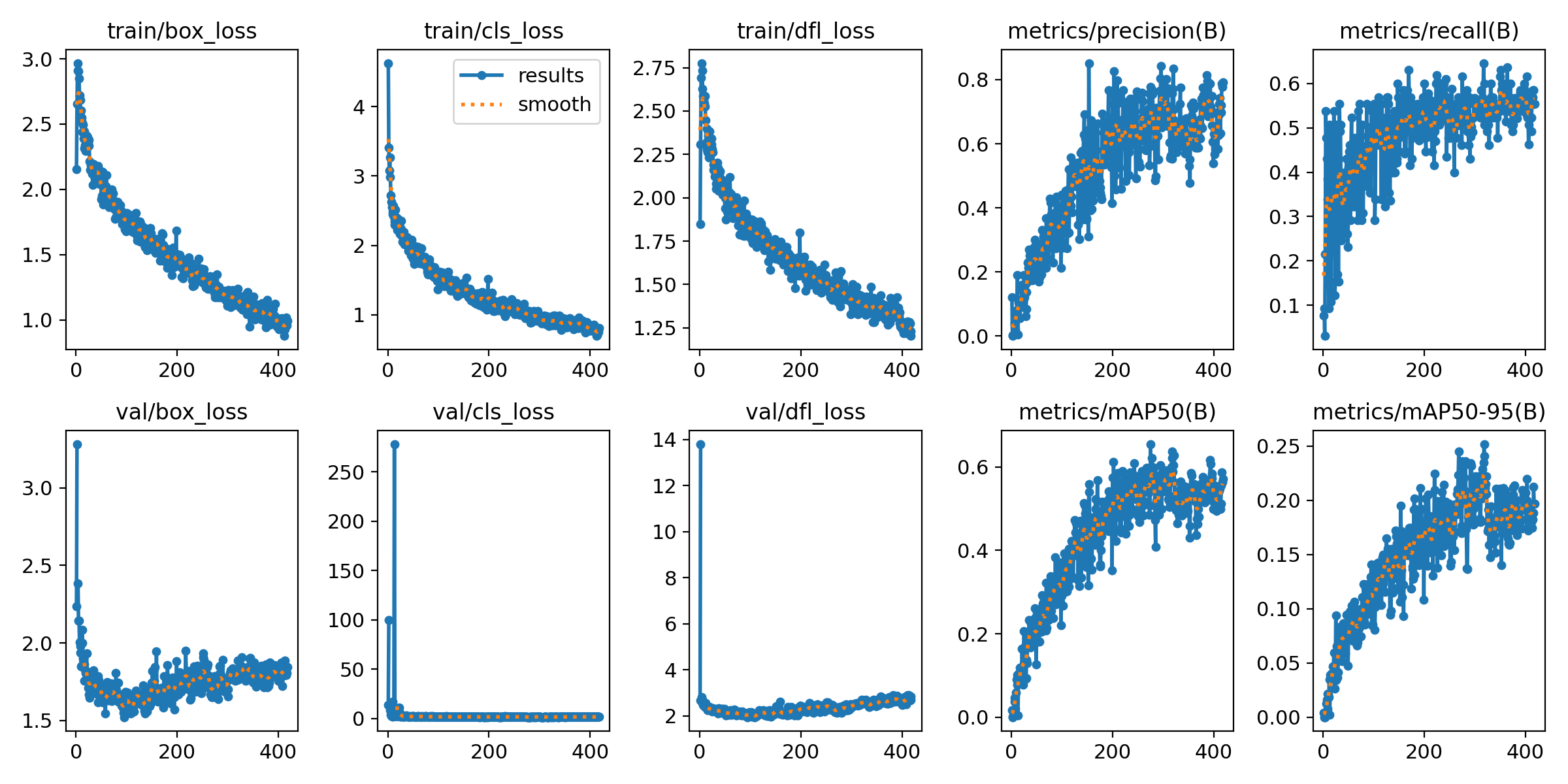}
	\caption{Statistics obtained after the training of the YOLO-v8-m model with the default hyper-parameters \cite{data2025}.} 
	\label{fig:v8_training}
\end{figure}

\begin{table*}[]
    \centering
    \caption{Accuracy of trained detection models on the test set (163 images) \cite{data2025}.}
    \label{table:res_yolo}
\begin{tabular}{|l|l|l|l|l|}
\hline
Model        & Precision & Recall & mAP@.5 & mAP@.95 \\
\hline
yolo-5n   & 0.47          & 0.51          & 0.40          & 0.15          \\
yolo-5s   & 0.47          & 0.57          & 0.50          & 0.21          \\
yolo-5m   & 0.53          & 0.66          & 0.56          & 0.23          \\
yolo-5l   & 0.37          & 0.61          & 0.36          & 0.17          \\
yolo-5x   & 0.58          & 0.57          & 0.46          & 0.18          \\
\hline
yolo-8n   & 0.66          & 0.48          & 0.49          & 0.24          \\
yolo-8m   & 0.64          & 0.68          & \textbf{0.62} & 0.25          \\
yolo-8x   & 0.51          & 0.60          & 0.47          & 0.17          \\
\hline
yolo-11n  & 0.61          & 0.61          & 0.53          & 0.23          \\
yolo-11m  & 0.36          & 0.60          & 0.40          & 0.17          \\
yolo-11x  & 0.41          & 0.59          & 0.34          & 0.14          \\
\hline
yolo-12n  & \textbf{0.66} & 0.51          & 0.54          & \textbf{0.25} \\
yolo-12s  & 0.57          & 0.47          & 0.51          & 0.23          \\
yolo-12m  & 0.45          & 0.49          & 0.42          & 0.21          \\
yolo-12l  & 0.24          & \textbf{0.70} & 0.30          & 0.12          \\
yolo-12x  & 0.33          & 0.49          & 0.33          & 0.14          \\
\hline
retdetr-l & 0.65          & 0.60          & 0.55          & 0.24          \\
retdetr-x & 0.62          & 0.54          & 0.46          & 0.20          \\
\hline           
\end{tabular}
\end{table*}

Based on our tests (Table~\ref{table:res_yolo}), we found that the best models are YOLO-8m, YOLO-12n, and REDetr-l. Among them, YOLO-8m stands out as the best overall, achieving the highest mAP50 (0.62) and mAP50-95 (0.25). YOLO-12n and REDetr-l follow closely, offering a strong balance of precision, recall, and mAP scores.
This suggests that, for this specific dataset, lightweight models generalize better than larger variants.

The weakest models are YOLO-12l, YOLO-12x, and YOLO-11x, which show significantly lower mAP scores (mAP50-95 between 0.12 and 0.14). 
YOLO-12l is the poorest performer overall, with only 0.30 in mAP50 and 0.12 in mAP50-95.
Again, this indicates that increasing model size does not improve (and may even degrade) performance in this setting.

\begin{figure}[h]
	\centering
	\includegraphics[width=.8\linewidth]{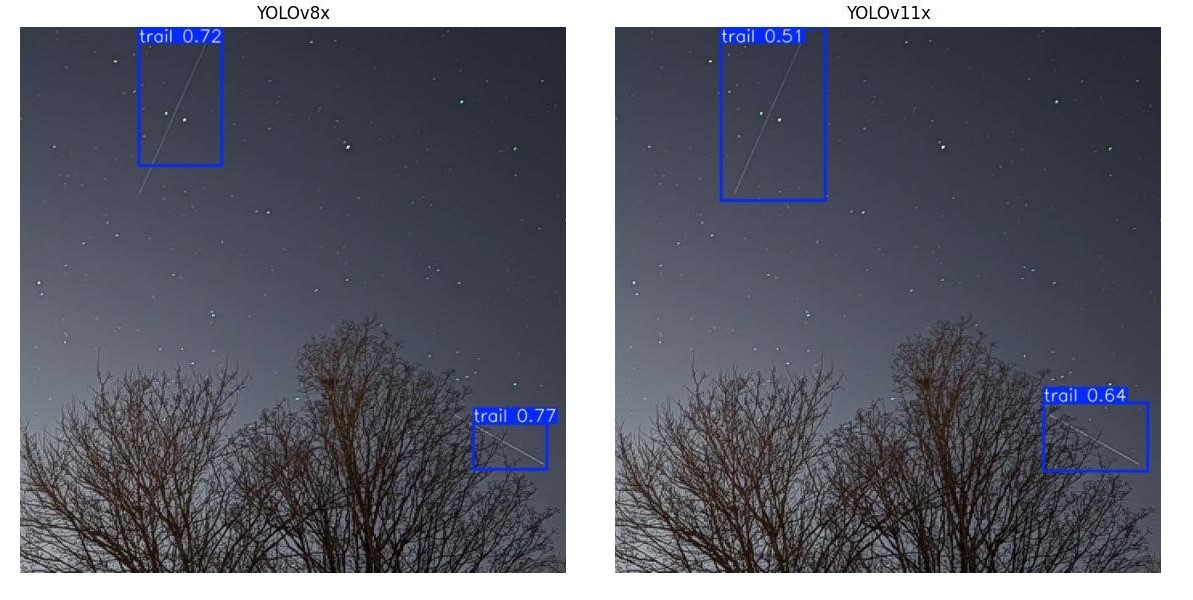}
	\caption{Example of inference with the trained yolo-8-x and yolo-11-x models: the second model is more efficient to detect efficiently the streaks \cite{data2025}.} 
	\label{fig:v8m_inference}
\end{figure}

\figurename~\ref{fig:v8m_inference} illustrates the predictions of two models (YOLO-v8-x and YOLO-v11-x) on a sample image from AstroSmartphoneDataset.

We have also inspected the results of some models on hyperlapse views captured with a Samsung S25 Ultra \footnote{\url{https://www.youtube.com/playlist?list=PLLu6LwGAL4dsInwt-VheX4GurEh8FdGAP}.}, providing a complementary real-world test scenario with fast motion and typical smartphone compression artifacts.

This type of model can be used to directly detect whether streaks appear during observations, for monitoring purposes (Space Domain Awareness) or simply to filter/reject impacted images if they should not contain such items.

It's a hot topic: the Centre for the Protection of the Dark and Quiet Sky from Satellite Constellation Interference (CPS), established by the International Astronomical Union (IAU) in April 2022, coordinates global efforts to mitigate the impact of satellite constellations on astronomy and the night sky.

\section{Robustness analysis}
\label{sec:robustness}

Given the inherently noisy nature of astronomical images, AstroSmartphoneDataset intrinsically contains a non-negligible level of noise, but it is important to check if the trained models are capable of making accurate detections when the noise is higher.
Inspired by \cite{parisot2025robustness}, we have therefore re-evaluated the models on different versions of the AstroSmartphoneDataset test dataset, applying various degrees of noise, and then collected the performance metrics (precision, recall, mAP50, mAP50@95).

There are several types of noise that can be found in images \cite{boncelet2009image}.
Three types of noise were tested during our experiments, as they commonly appear in astronomical images:
\begin{itemize}
\item Gaussian noise, caused by camera electronics or thermal effects, adds small random variations to each pixel, making the image look grainy.
\item Poisson noise, or photon noise, comes from the discrete nature of light, with brighter areas showing more fluctuations than darker ones.  
\item Salt-and-Pepper noise, caused by sensor errors or transmission problems, randomly turns some pixels completely black or white, creating scattered spots.
\end{itemize}

To this end, we wrote a Python script to load test data (images and expected annotations), add noise to images by keeping the same annotations, compute the predictions with the detection models, and then evaluate the metrics.

The following Python code was used to add Gaussian noise and Salt-and-Pepper noise in images:

\begin{lstlisting}
def add_gaussian_noise(img, level):
    noise = np.random.normal(0, level, img.shape).astype(np.float32)
    noisy_img = np.clip(img.astype(np.float32) + noise, 0, 255).astype(np.uint8)
    return noisy_img

def add_poisson_noise(img, level, max_level=25):
    if level <= 0: return img.copy()
    img_norm = img.astype(np.float32) / 255.0
    scale_for_poisson = 50
    noisy = np.random.poisson(img_norm * scale_for_poisson) / scale_for_poisson
    alpha = level / max_level  
    img_out = (1 - alpha) * img_norm + alpha * noisy
    img_out = np.clip(img_out * 255.0, 0, 255).astype(np.uint8)
    return img_out

def add_salt_and_pepper(img, level):
    if level<=0: return img.copy()
    p=np.clip(level/100,0,0.25);
    out=img.copy();
    r=np.random.rand(*img.shape[:2])
    out[r<p/2]=255;
    out[r>1-p/2]=0
    return out
\end{lstlisting}

Given the large number of combinations to process, running the Python script sequentially with dedicated parameters would have been prohibitively time-consuming. 
As in the model training phase, computations were therefore parallelized on MeluXina’s GPU nodes using SLURM job arrays, with each batch assigned to a specific noise type and noise level.

\begin{figure}[!h]
        \center{\includegraphics[width=0.7\textwidth]{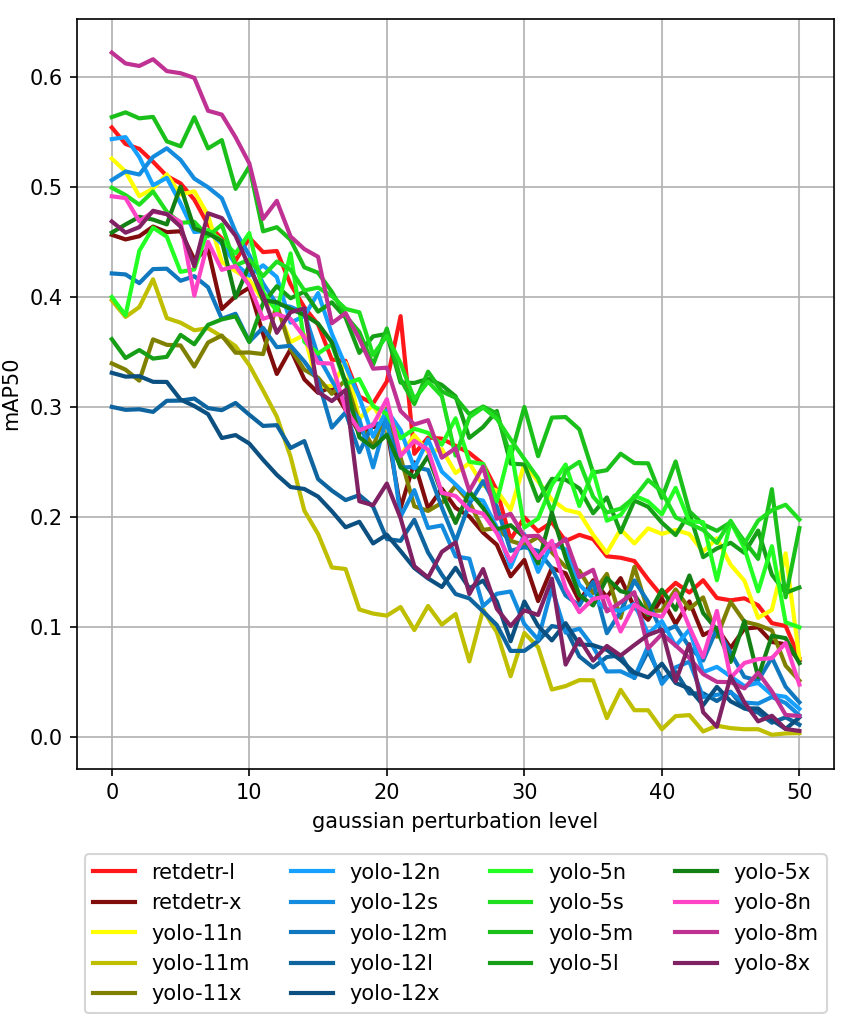}}
        \caption{Effect of Gaussian noise on the detection models accuracies: the x axis show the level of noise applied on the test set of AstroSmartphoneDataset and the y axis shows the corresponding mAP50. }
        \label{fig:gaussian}
\end{figure}

\begin{figure}[!h]
        \center{\includegraphics[width=0.7\textwidth]{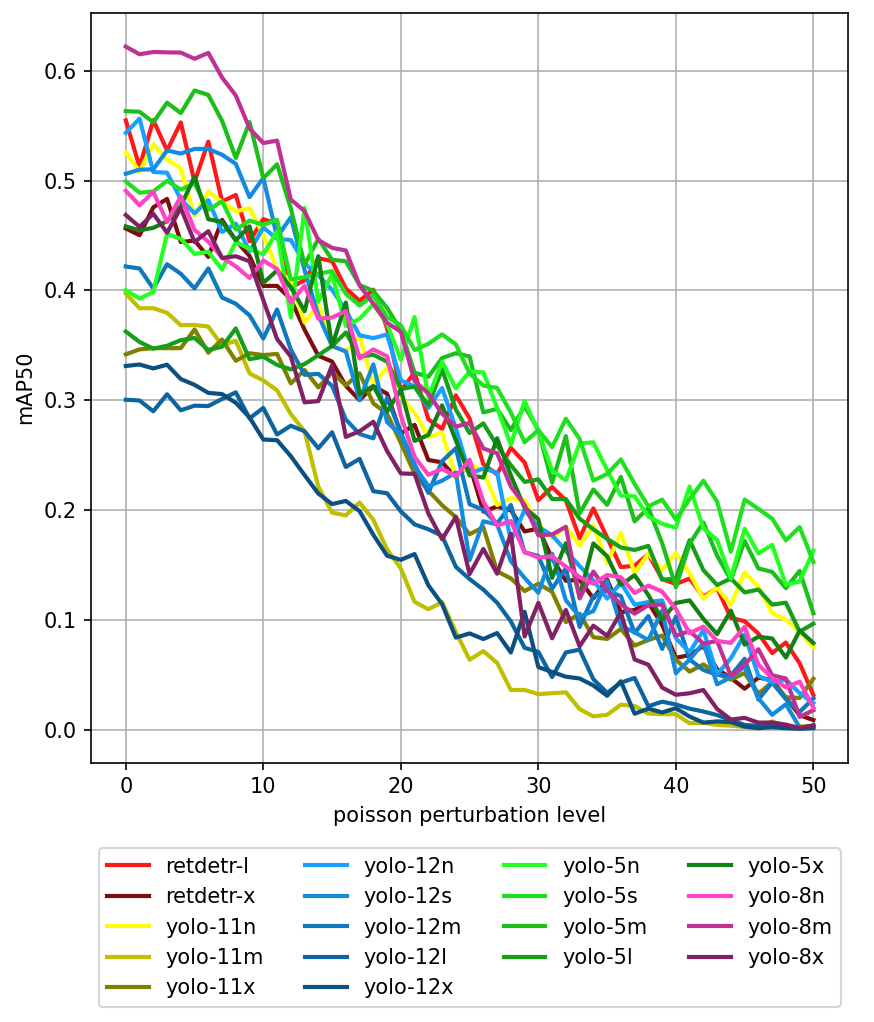}}
        \caption{Effect of Poisson noise on the detection models accuracies: the x axis show the level of noise applied on the test set of AstroSmartphoneDataset and the y axis shows the corresponding mAP50. }
        \label{fig:poisson}
\end{figure}

\begin{figure}[!h]
        \center{\includegraphics[width=0.7\textwidth]{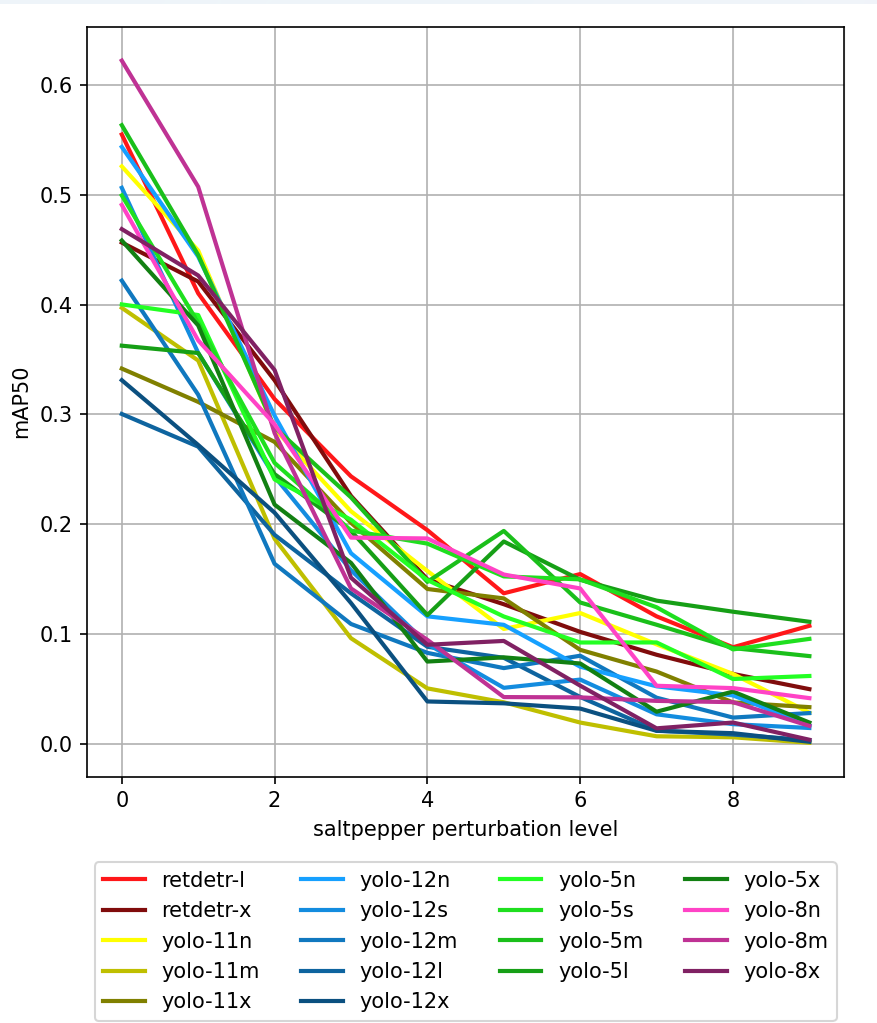}}
        \caption{Effect of Salt-and-Pepper noise on the detection models accuracies: the x axis show the level of noise applied on the test set of AstroSmartphoneDataset and the y axis shows the corresponding mAP50. }
        \label{fig:saltpepper}
\end{figure}

Across our experiments (Figures \ref{fig:gaussian}, \ref{fig:poisson}, \ref{fig:saltpepper}), it is evident that gradually introducing noise highlights the fact that the smallest versions (yolo-5n, yolo-8n, yolo-12n) appear to be more robust to small perturbations compared to the very large versions (yolo-11x, yolo-12x).
We can also observe that the YOLOv5 and YOLOv8 models perform relatively better across the entire range of perturbations compared to YOLOv11 and YOLOv12, which drop off more quickly.
By comparison, The two RETDETR models follow an intermediate trajectory: initially accurate, their degradation is more linear than that of some YOLO versions.

While not directly linked to noise, we also examined the effect of JPEG quality variations on the model’s robustness to compression:
\begin{lstlisting}
def add_jpeg_perturbation(img, level):
    if level <= 0: return img.copy()
    _, enc = cv2.imencode(".jpg", img, [int(cv2.IMWRITE_JPEG_QUALITY), 100-level])
    return cv2.imdecode(enc, 1)
\end{lstlisting}

\begin{figure}[!h]
        \center{\includegraphics[width=0.7\textwidth]{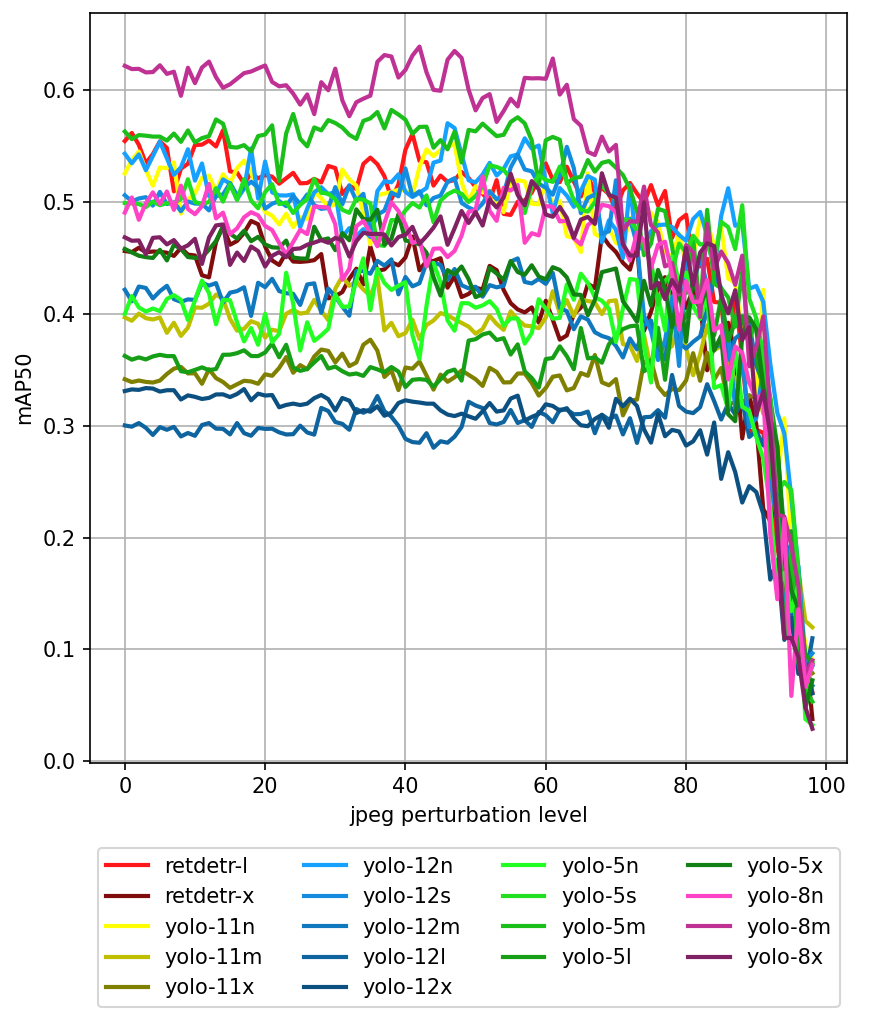}}
        \caption{Effect of JPEG compression artefacts on the detection models accuracies: the x axis show the level of compression degradation applied on the test set of AstroSmartphoneDataset and the y axis shows the corresponding mAP50. }
        \label{fig:jpeg}
\end{figure}

In Figure \ref{fig:jpeg}, we can see that the models are not particularly sensitive to this type of compression, as long as it is not too severe. 
Moreover, the compression does not really change the hierarchy of models in terms of efficiency.

\section{Discussion and perspectives}
\label{sec:discussion}

This paper primarily aims to present the approach we followed to identify the model(s) most suitable for detecting trails in smartphones images, while remaining robust enough to adapt to varying situations. 
Noise is a particularly significant factor in night-time photography: although the goal is always to improve the signal-to-noise ratio during data capture, high noise levels can still occur, requiring algorithms that are sufficiently effective to handle them. 
In this specific case, the smallest trained YOLO models (especially 5 and 8) seems well suited.
 
The work also provided an opportunity to reuse a toolbox for the training and in-depth evaluation of detection models using a HPC infrastructure, introduced in \cite{parisot2025robustness}.
The toolbox consists in Python and Bash scripts (using SLURM) allowing to reproduce these tests on new models and to easily add metrics, such as robustness to background variations or noise. 
This provides a solid basis for extending the work with Explainable AI (XAI) techniques.

Trail detection could also be improved with other techniques, such as unsupervised or self-supervised learning. 
As preproceesing steps, it is possible to consider tasks like autoencoding, clustering, contrastive learning, and Generative Adversarial Networks (GAN). 
It can also be leveraged for transfer learning, using pre-trained models (ResNet) to extract features or generate pseudo-labels with AI models like Contrastive Language–Image Pretraining (CLIP) \cite{radford2021learning}. 

Other use cases can be carried out on AstroSmartphoneDataset, with an additional annotation effort (as for the detection of streaks presented in the previous section):
\begin{itemize}
\item One example is the possibility of creating an image segmentation model, to be able to clearly distinguish what is sky and what is landscape: YOLO can also be used for this type of task \cite{kang2023real}.
\item Another example is the design of an Image Quality Assessment (IQA) system for this kind of astronomical images captured with smartphones, again taking into account the hybrid aspect of images: we could imagine a No Reference IQA system that assesses both the quality of the sky (shape of the stars, darkness of the background, etc.) and the quality of the foreground or background elements: a technique like CLIP-IQA could be a good basis \cite{wang2023exploring}.
\end{itemize}

Another extension of trail detection is research about light pollution. 
By collecting images from locations all over the world, it may contribute to a global analysis of how artificial light impacts visibility in the night sky \cite{munoz2022citizen}. 
This would assist citizen science projects and environmental studies of light pollution. 
The large number of images captured, can potentially enable scientists and environmental groups to better understand the patterns and extent of light pollution, a task that would be difficult with stationary and traditional equipment. 
This would allow amateur astronomers and citizen scientists to contribute together to such global initiatives.

All these perspectives open the door to the creation of new processing methods for the data produced by a mechanism similar to that used to generate the images in this dataset.

There is one particular limitation, specific to datasets for Machine Learning/Deep Learning purposes: the models trained/validated on AstroSmartphoneDataset will only be valid and effective if they are applied to similar images, i.e. captured with the same types of smartphones, or at least with similar characteristics (sensors, etc.), but also with similar shooting conditions.

\section{Conclusion and perspectives}
\label{sec:conclusion}

In this paper, we have introduced and described AstroSmartphoneDataset, a collection of widefield astronomical images captured with various smartphones since 2021 from different locations in France. 
This dataset represents a valuable resource for studying and improving image processing techniques for astronomical photography on mobile devices. 
By providing a diverse and representative dataset of the current capabilities of these devices, we pave the way for new advancements in Deep Learning applied to mobile astrophotography. 

We have also demonstrated the potential of modern object detection architectures, such as recent YOLO and RET-DETR, for the challenging task of trails detection in AstroSmartphoneDataset. 
Leveraging an HPC infrastructure allowed us to efficiently train and evaluate multiple models under a variety of conditions, providing a basis for performance comparison.


In future work, we will continue to capture additional images with other models of smartphones and from other locations, to improve dataset generalizability.
Moreover, we will use the data to design and train tiniest Deep Learning models, with a view to embed them directly in smartphones: this could enable real-time inference, allowing users to instantly analyze their astrophotography images without the need for powerful computing infrastructures. \\

\noindent \textbf{Acknowledgements}: This research was funded by the Luxembourg Institute of Science and Technology (LIST), during the NEOD project (\url{https://www.list.lu/en/informatics/project/neod/}). The simulations were performed on the Luxembourg national supercomputer MeluXina. The authors gratefully acknowledge the LuxProvide teams for their expert support. \\

\noindent \textbf{Data availability}: AstroSmartphoneDataset is available in an open archive on Zenodo \url{https://doi.org/10.5281/zenodo.14933725}, and an describing web page is maintained by authors on github \url{https://github.com/oparisot/AstroSmartphoneDataset}. Additional materials used to support the results of this paper are available from the corresponding author upon request.

\bibliographystyle{splncs04}
\bibliography{refs}

\end{document}